\documentclass[conference]{IEEEtran}
\usepackage[T1]{fontenc}
\usepackage{amsmath,amssymb,amsthm}
\usepackage{graphicx,booktabs,array,tabularx}
\usepackage{cite,url,balance}
\usepackage[letterpaper,margin=1in]{geometry}
\usepackage[hidelinks]{hyperref}
\newtheorem{proposition}{Proposition}
\title{Lifecycle Cost Modeling for Shared Enumeration and Redundant Computation Elimination}
\author{\IEEEauthorblockN{Xiangyu Wang and Weidong Wang\textsuperscript{*}}
\IEEEauthorblockA{School of Computer Science, Beijing University of Technology\\
Beijing, China\\
\texttt{wangxiangyu@emails.bjut.edu.cn}, \texttt{wangweidong@bjut.edu.cn}\\
\textsuperscript{*}Corresponding author: Weidong Wang}}
\begin{document}
\maketitle

\begin{abstract}
Sharing an enumeration mapping reduces duplicate mappings and identifier conversions, but can inflate the storage of small collections whose elements receive large identifiers. Building on MEMOIR and Automatic Data Enumeration (ADE), we combine sharing-partition selection with optimization of the generated code. A lifecycle cost model reconstructs first-registration order and instance growth to estimate initialization, relocation, scanning, and additional enumeration operations. Work lower bounds guide selective exact evaluation. An execution optimizer then rewrites eligible layouts and eliminates computation according to result uses; supported count simplifications also adjust partition costs. Across 23 cases covering 20 programs, the complete pipeline achieves confirmed speedups in 10 cases spanning eight programs; two cases become slower while using less memory. For points-to analysis, the combination outperforms either stage alone. Across nine analysis cases, selective evaluation preserves exhaustive replay's choices while reducing the sum of median generation times from 127.952 to 8.630 seconds. Fixed executables yield confirmed gains on five of eight additional inputs.
\end{abstract}

\section{Introduction}
Cardinality does not determine a collection's storage extent. A bitmap storing only identifiers 500,000 and 700,000 requires at least 700,001 bits. Private enumeration could map these elements to 0 and 1, but exchanging them with other domains may require additional lookups. ADE already identifies this storage--conversion tradeoff~\cite{ade}.

ADE provides enumeration, sharing, propagation, and conversion elimination in MEMOIR~\cite{ade,memoir}. We select sharing partitions without executing every candidate, then optimize their generated code.

Two observations guide the design. First, registration order determines element identifiers, while instance insertion order determines when storage grows. Equal domain sizes and final cardinalities can therefore conceal different initialization and relocation costs. Second, some operations compute more information than their callers need: exact cardinalities may serve only emptiness or growth tests. Eliminating such counts also removes scan savings that could otherwise justify a domain split. Partition selection should account for the work remaining after execution optimization.

Our contributions are:
\begin{enumerate}
\item \textbf{Lifecycle-based partition generation.} A reference profile supports storage and enumeration cost estimates. Ordered replay relates identifier assignment to individual instance growth; work lower bounds restrict exact evaluation to groups that can affect selection.
\item \textbf{Representation-aware execution optimization.} Analysis of ADE-generated code identifies eligible contiguous layouts, field accesses, and count simplifications. Supported count-elimination plans adjust partition costs and are rechecked after candidate generation.
\end{enumerate}
MEMOIR supplies the collection static single assignment (SSA) representation, and ADE supplies enumeration. We evaluate our partitioning and execution modules separately and together, distinguishing model choices, analysis cost, and application performance.

\section{Objects and Pipeline}
\subsection{Families, Domains, and Runtime Instances}
\begin{figure}[t]
\centering
\includegraphics[width=\columnwidth]{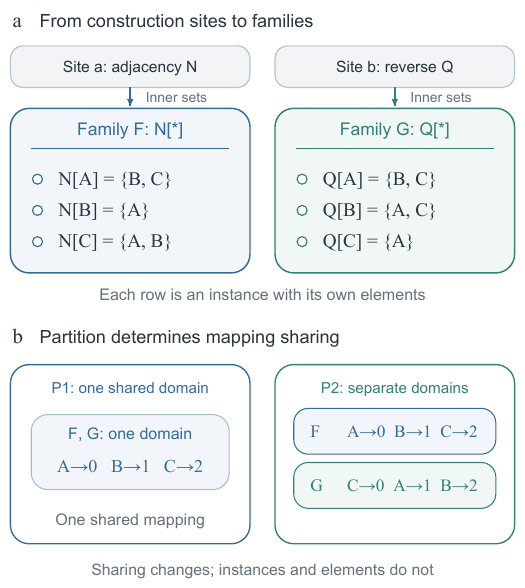}
\caption{(a) Construction sites define families; each row is an instance. (b) Partitioning changes mapping sharing, not collection contents. Identifiers are illustrative.}
\label{fig:families}
\end{figure}

MEMOIR preserves construction, access, and nesting relationships, which ADE uses to generate enumeration code~\cite{memoir,ade}. Consider a directed graph represented by adjacency map $N$ and reverse-adjacency map $Q$: $u\in N[v]$ iff $v\in Q[u]$. In Fig.~\ref{fig:families}(a), $N[A]$ and $N[B]$ are distinct runtime \emph{instances}. Their common nested collection position defines family $F$, denoted \texttt{N[*]}; the collections \texttt{Q[*]} form family $G$. Equal contents do not make two instances members of the same family.

A \emph{family} is identified by its original allocation identity and full nesting path, following MEMOIR/ADE's object representation. The identity denotes a construction operation, not a runtime address; the path distinguishes nested elements and fields. For example, an entry $T[A]=(\{B,C\},B)$ has collection position \texttt{T[*].0} and scalar position \texttt{T[*].1}. Scalar positions participating in identifier propagation are tracked as well.

An \emph{enumeration domain} comprises positions sharing an encoder, which maps original keys to identifiers, and a decoder, which recovers keys. A \emph{sharing partition} $P$ groups these positions: $P_1=\{\{F,G\}\}$ shares a domain, while $P_2=\{\{F\},\{G\}\}$ separates them. All instances of a private family still share one mapping. Instances retain separate element storage: one large identifier can force several instances to grow independently. Growth is therefore charged per instance and mapping maintenance per domain. Positions that must share form indivisible selection units; partitions remain within ADE's legal space.

\subsection{From Reference Profile to Executable}
The system instruments ADE's default-partition code and executes it on a reference input. The \emph{reference profile} associates key uses, operations, and allocation/release events with instances and families. Reusing a released address starts a new instance lifecycle.

\begin{figure*}[t]
\centering
\includegraphics[width=\textwidth,trim=0 39 0 9,clip]{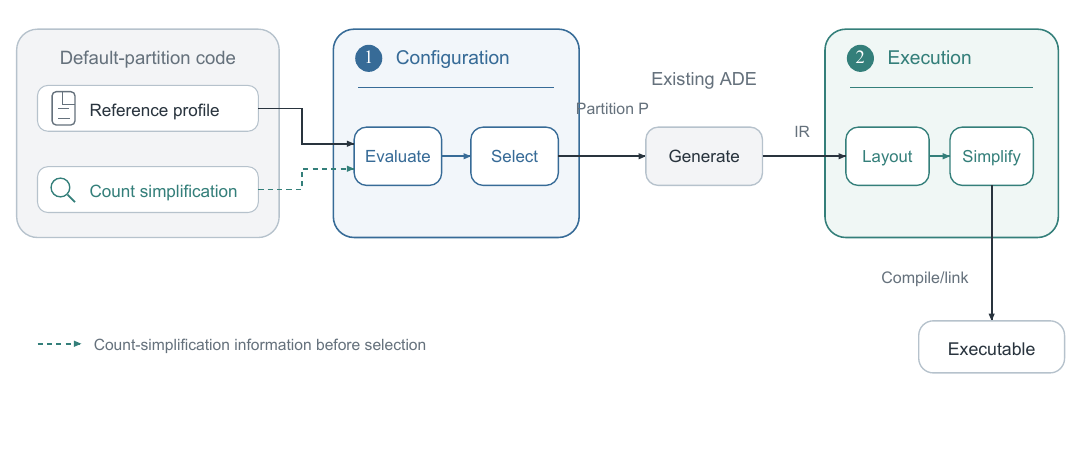}
\caption{Two-module pipeline. Default-code observations and count-simplification analysis inform selection. Existing ADE realizes partition $P$; execution optimization rewrites the resulting IR. Dashed edges carry preselection simplification information.}
\label{fig:flow}
\end{figure*}

As Fig.~\ref{fig:flow} shows, the configuration module consumes this profile and count-simplification analysis of the default code. It emits a family-to-group mapping. ADE realizes the partition as intermediate representation (IR) containing mapping allocation, key lookup and registration, identifier conversion, and collection accesses. The partition fixes sharing relationships, not concrete keys: key-to-identifier assignments are established anew at runtime.

The execution module first rewrites eligible layouts and their accesses, then simplifies computations using the resulting interfaces. For example, it can store the fields of two-integer records in separate arrays, or pack nested collections that become read-only after construction and locate each by offset and length. Analysis before selection identifies potentially removable count pairs; actual rewrites occur on the new candidate IR, where their conditions are checked again. Compilation and linking produce the executable.

\section{Lifecycle Cost Model and Selection}
\subsection{Identifier Reconstruction and Growth}
An ordered profile provides the event sequence $\tau=(e_1,\ldots,e_r)$, where $e_t$ is the $t$th operation. Registration events record keys used at enumeration lookup/registration sites; insertion events identify the key and receiving instance. Allocation and release delimit lifecycles. A recurring key receives a new candidate identifier only if its candidate group has not registered it.

For group $G\in P$ and original key $k$, let $\operatorname{id}_{G,\tau}(k)$ be the identifier assigned from zero in first-registration order. Changing $G$ can change both participating keys and their order. For an initially empty, insertion-only instance $i$, let $\mathcal{K}_i(\tau)$ be its inserted keys. Its required extent is
\begin{equation}
 L_i(G,\tau)=\max_{k\in\mathcal{K}_i(\tau)}
 \bigl(\operatorname{id}_{G,\tau}(k)+1\bigr),
 \label{eq:extent}
\end{equation}
with $L_i=0$ for an empty key set. If registration order is $B,A,C$, an instance containing only $B,C$ has cardinality two but extent three. Extent differs from reserved capacity; bitmaps convert it to machine words. Growth is accumulated per instance, not by applying the full domain size to every instance.

\paragraph{Why order matters.}
Suppose families $F$ and $O$ share a mapping over original keys $0,\ldots,M$. These values denote keys, not assigned identifiers. Family $O$ first registers $1,\ldots,M,0$, assigning key 0 identifier $M$. Family $F$ has $N$ singleton instances receiving key 0 and one instance receiving $1,\ldots,M$. Shared value arrays initialize
\begin{equation}
 I_{\mathrm{share}}=N(M+1)+M
\end{equation}
positions. With private enumeration for $F$, singleton-first insertion assigns key 0 identifier 0 and initializes $N+M+1$ positions. Populating the multi-element instance first restores $N(M+1)+M$. Both executions have the same keys, instance counts, cardinalities, and insertion counts. For $M=2,N=3$, sharing initializes 11 positions and separation either 6 or 11. At unit initialization cost and added conversion cost 2, with other costs equal, separation costs 8 or 13, reversing the preferred choice. This constructed example identifies information absent from aggregate counts.

\paragraph{Growth work.}
For the value-array implementation, let $s$ be the current length, $c$ the capacity, and $n>s$ the requested length. Initialization $I$, relocation $R$, and new capacity $c'$ satisfy
\begin{equation}
 \begin{aligned}
 I&=n-s,\qquad R=s\,\mathbf{1}[n>c],\\
 c'&=\max(n,2s)\quad(n>c).
 \end{aligned}
 \label{eq:growth}
\end{equation}
Without reallocation, capacity remains $c$ and no old data moves. For bitmaps, work is measured in machine words; enumeration hash-table maintenance is modeled separately. Clears, state copied from other objects, and new lifecycles require known initial states before the corresponding estimate can be applied.

\begin{proposition}
If candidate and reference executions have corresponding original-key registration, instance insertion, and lifecycle events, and the same growth rule, replay reconstructs candidate initialization and relocation work for those events.
\end{proposition}
\begin{proof}
Start the simulation and candidate execution with identical mapping and instance states. Corresponding registrations assign identical next identifiers; insertions therefore update identical lengths and capacities. Allocation and release delimit the same states. Induction over events gives equal growth work.
\end{proof}

For an initially empty, insertion-only scalar value array without state copied from another object, $u$ distinct keys require at least $u$ initialized positions. Relocation has lower bound zero: sufficient storage could be allocated before any old elements need copying.
\begin{proposition}
For a monotone growth segment without initially reserved capacity, clears, or state copied from another object, cumulative relocation under~\eqref{eq:growth} is at most $3L$ and initialization plus relocation at most $4L$, where $L$ is the final length.
\end{proposition}
\begin{proof}
Use $\Phi=2s-c$. Initially $s=c=0$; growth maintains $s\leq c\leq2s$, hence $\Phi\geq0$. Without reallocation, $R+\Delta\Phi=2(n-s)$. With reallocation, $c<n$ and $c'\geq2s$ imply $R+\Delta\Phi\leq3(n-s)$. Summing telescopes the potential and gives $\sum R\leq3L$; initialization totals $L$.
\end{proof}
Changes in event order or instance populations require rechecking correspondence. Semantic preservation is a separate obligation. Keys and frequencies must come from the same reference run, with address reuse separated by lifecycle. Regions with unresolved identity, lifecycle, or prices retain the default; missing information is not zero work.

\subsection{Objective and Selective Evaluation}
For partition $P$, let $H(P)$ be growth and scan cost, $D(P)$ mapping-maintenance cost, $F(P)$ fixed per-domain cost, and $Q(P)$ lookup/decoding cost added relative to default $P_0$. Operation-specific prices convert positions, words, and queries to common time units. The selection objective is
\begin{align}
 J(P)&=H(P_0)-H(P)-(1+m)A(P),\\
 A(P)&=Q(P)+[D(P)-D(P_0)]_+\notag\\
 &\quad+[F(P)-F(P_0)]_+,
 \label{eq:objective}
\end{align}
where $[x]_+=\max(0,x)$ and $m=0.2$ adds a 20\% margin to additional burden. Only legal candidates with $J(P)>0$ replace the default. Default and candidate estimates use the same supported count-simplification rules, whose applicability is rechecked after code generation.

Microbenchmarks price initialization, relocation, and word operations, accounting for element types and strides; decoding uses a 1\,ns approximation. Added enumeration operations follow dataflow and site frequencies: a formerly direct identifier transfer may require decoding and a lookup in another domain, whose keys must also be registered and stored. Model comparisons use the same prices. Cache behavior and allocation can affect measured time; peak RSS is measured separately rather than derived from this time objective.

\paragraph{Evaluation strategies.}
\emph{Exhaustive ordered replay} reconstructs identifiers and simulates instance growth for every legal candidate group from one reference trace. \emph{Growth-simulation reuse} caches growth results when the same family, insertion trace, and backend receive identical identifier sequences; conversion costs remain separate. \emph{Selective exact evaluation} uses growth lower bounds to replay only unresolved groups that can affect selection. All use the same legal space and objective.

\paragraph{Selective replay.}
Lower bounds on growth costs not yet replayed give an optimistic benefit bound $U$. Let $B$ denote the best fully evaluated benefit. If $U>B$, replay an unresolved group in the optimistic partition and solve again. At $U=B$, the remaining costs cannot improve the objective. When ties follow a fixed order, the solver also resolves costs that could change the tied choice.

For $n$ indivisible units, let $S$ be the remaining units, $c(T)$ the cost of grouping subset $T$, and $V(S)$ the minimum total cost, with $V(\varnothing)=0$. Under additive costs, fixing $a\in S$ gives
\begin{equation}
 V(S)=\min_{T\subseteq S,\,a\in T}\{c(T)+V(S\setminus T)\}.
\end{equation}
The subset dynamic program takes $O(3^n)$ time and $O(2^n)$ space. For nonadditive positive-part terms, separate cost dimensions are retained. A state is discarded only if another is no worse in every dimension and better in at least one. Exact solving applies to regions of at most 12 units; a search terminated by budget exhaustion does not certify optimality. Larger regions use heuristic merging and comparison with the default.

Replay uses an immutable, instance-indexed trace; reuse checks count toward analysis time.

\section{Representation-Aware Execution Optimization}
\subsection{Layouts and Result Uses}
ADE lowers the chosen partition to enumeration and storage accesses. Our execution module identifies construction origins, use scope, read/write phases, and access relationships. Collections whose construction accesses are confined to the analyzed code and whose later uses are read-only may use packed contiguous storage. Eligible two-integer records can use separate field arrays. Replacement allocation and access code preserves logical contents.

Computation rewrites are based on the resulting storage interfaces. A partition alone does not establish which array an access reaches or whether two queries target one collection. Count elimination checks target identity, other result uses, and intervening operations that may modify state or expose observations.

For union target $S$ and source $T$, the original code may compare cardinalities before and after updating $S$ only to test growth. If exact counts have no other uses and path/storage checks hold, initialize $\mathrm{changed}$ to false and process 64-bit words $S_j,T_j$ as
\begin{equation}
 \begin{aligned}
 \mathrm{changed}&\leftarrow\mathrm{changed}\lor((S_j\lor T_j)\ne S_j),\\
 S_j&\leftarrow S_j\lor T_j.
 \end{aligned}
\end{equation}
The inner OR is bitwise; a changed word signals a new element. Missing target words are zero. All union writes must complete even after the flag becomes true. The original computation is retained when accesses or paths are unsupported, or when exact counts have other uses.

\subsection{Connecting Rewrites to Selection}
A smaller bitmap makes counts cheaper, but a removed count has no scan cost to save. Crediting those scans could therefore favor an otherwise unprofitable domain split. The configuration module matches default-code count-elimination plans to reference frequencies and estimates remaining scans plus change-detection work. This interface credits only supported count pairs for union-growth detection; emptiness tests and other operations retain their scan budgets.

For a family in the default profile, let $N$ be the number of cardinality calls, $W$ their total scanned words, $K$ the number of removable calls, and $b$ the maximum words per call. Then
\begin{equation}
 \max(0,W-Kb)\leq W_{\mathrm{remain}}\leq\min\{W,(N-K)b\}.
 \label{eq:residual}
\end{equation}
Removed calls save at most $Kb$; remaining calls scan at most $(N-K)b$ and no more than $W$. Costs are not reduced uniformly by $K/N$. When a candidate changes storage extent, the model updates the bound; additional change-detection work is priced separately.

Before selection, plans are associated with functions, families, and sites, and a second partition is saved without elimination credit. After generation, rewrite records are checked against the target collection, result uses, and removed counts specified in the plan. If this check fails, the candidate is retained only if it matches the saved partition selected without count-elimination credit. Selection thus anticipates rewrites without assuming that default-code conditions automatically hold in candidate code.

\section{Evaluation}
\begin{table*}[t]
\centering\footnotesize
\setlength{\tabcolsep}{3pt}
\caption{Comparison over 23 cases. $D0/D1$: ADE default partition without/with our execution optimization; $G0/G1$: generated partition without/with it. Times are seven-run screening medians (seconds); memory is screening peak RSS (MiB). The last column classifies $G1$ against $D0$ using confirmation-batch time changes. $^{\dagger}$ marks repaired input or traversal conditions. Identical binaries reuse samples.}
\label{tab:all}
\begin{tabular}{lrrrrrrl}
\toprule
Program/input & No ADE & $D0$ & $D1$ & $G0$ & $G1$ & Memory: No ADE/$D0/G1$ & Timing outcome\\
\midrule
Betweenness centrality & 6.354 & 4.782 & 4.829 & 4.782 & 4.829 & 407.04 / 313.73 / 191.00 & Magnitude $<5\%$\\
Bipartition & 66.816 & 48.227 & 49.190 & 48.227 & 49.190 & 41.50 / 41.38 / 41.25 & Magnitude $<5\%$\\
Breadth-first search & 249.281 & 45.128 & 20.806 & 45.128 & 20.806 & 819.72 / 785.73 / 184.83 & Faster 53.68\%\\
Community detection & 664.685 & 283.690 & 283.497 & 283.690 & 283.497 & 341.51 / 352.18 / 352.06 & Same binary\\
Connected components & 14.308 & 9.083 & 8.080 & 9.083 & 8.080 & 801.82 / 800.61 / 184.70 & Faster 10.63\%\\
Frequent itemset mining & 89.189 & 60.611 & 60.592 & 60.611 & 60.592 & 267.53 / 340.44 / 340.32 & Same binary\\
Independent set$^{\dagger}$ & 55.639 & 14.834 & 15.809 & 14.834 & 15.809 & 542.59 / 536.53 / 296.96 & Slower 5.95\%\\
k-core & 8.897 & 8.401 & 7.367 & 8.401 & 7.367 & 816.95 / 789.73 / 184.82 & Faster 11.42\%\\
k-truss$^{\dagger}$ & 34.156 & 5.445 & 5.881 & 5.445 & 5.881 & 109.64 / 110.30 / 91.83 & Slower 8.36\%\\
Matching & 539.836 & 468.910 & 468.870 & 468.910 & 468.870 & 2113.70 / 2079.10 / 2079.10 & Same binary\\
Minimum spanning tree & 56.231 & 31.043 & 29.954 & 31.043 & 29.954 & 7926.04 / 7561.29 / 6893.75 & Magnitude $<5\%$\\
PageRank & 107.331 & 64.224 & 16.371 & 64.224 & 16.371 & 1570.66 / 1549.62 / 363.04 & Faster 74.56\%\\
Points-to/SQLite & 988.143 & 380.187 & 186.271 & 66.124 & 40.184 & 1303.46 / 1973.56 / 565.20 & Faster 89.43\%\\
Preflow-push & 297.901 & 136.780 & 137.672 & 136.780 & 137.672 & 1006.86 / 898.33 / 898.32 & Same binary\\
Single-source shortest path & 344.771 & 51.386 & 51.150 & 51.386 & 51.150 & 369.47 / 365.19 / 365.19 & Same binary\\
Triangle counting & 514.553 & 191.962 & 152.973 & 191.962 & 152.973 & 285.03 / 302.72 / 180.12 & Faster 20.31\%\\
HITS/HepPh & 1.092 & 0.551 & 0.551 & 0.321 & 0.322 & 32.66 / 79.68 / 52.94 & Faster 41.43\%\\
Matrix completion/Jester-1 & 2.296 & 2.038 & 2.039 & 0.786 & 0.781 & 112.22 / 2682.54 / 49.41 & Faster 61.90\%\\
GAP connected components & 0.025 & 0.028 & 0.021 & 0.028 & 0.021 & 7.62 / 15.38 / 5.38 & Baseline $<50$\,ms\\
PBBS dedup./exponential & 1.642 & 1.500 & 1.508 & 1.500 & 1.508 & 158.17 / 229.03 / 229.03 & Same binary\\
PBBS dedup./random & 4.595 & 3.683 & 3.681 & 3.683 & 3.681 & 382.52 / 486.09 / 486.09 & Same binary\\
Matrix completion/Jester-2 & 2.220 & 1.940 & 1.942 & 0.787 & 0.790 & 106.15 / 2381.82 / 44.82 & Faster 59.20\%\\
Matrix completion/Jester-3 & 0.838 & 1.596 & 1.595 & 0.309 & 0.309 & 44.40 / 2654.70 / 29.13 & Faster 80.69\%\\
\bottomrule
\end{tabular}
\end{table*}

\subsection{Design and Validation}
We evaluate 23 cases from 20 programs: ADE's 16 programs plus HITS, matrix completion, GAP connected components, and PBBS deduplication. Three matrix inputs and two deduplication inputs are cases of the same respective programs. SQLite is analyzed by the points-to program; the database engine itself is not optimized.

Experiments use an Intel Core i5-13400F and LLVM 18, with processes pinned to the same logical processor. $D0$ and $D1$ use ADE's default partition, with our execution optimization disabled and enabled, respectively; $G0$ and $G1$ use our generated partition under the same two settings. All use common compilation/linking, with a no-ADE baseline. The full matrix includes older generator/cost variants: 11 nominal combinations and 253 cells. Their partitions coincide on these cases; identical binaries reuse samples. Table~\ref{tab:all} presents the five principal combinations.

Times in seconds are reported to three decimal places; percentages, performance classifications, and break-even counts use unrounded data. Diagnostic and timing builds are separate. Screening and confirmation each use seven paired, block-interleaved runs. A speedup is confirmed only if the baseline takes at least 50\,ms, the median time reduction is at least 5\%, and every paired difference indicates an improvement in each batch; regressions use the symmetric rule. Breadth-first search (BFS) checks complete distance results from the same 100 source vertices; points-to analysis checks normalized relations. Fourteen cases have complete-result or task-property checks; nine primarily use summaries. For each case, both batches come from one measurement campaign; samples from different campaigns are not pooled.

Independent set uses a loop-free, deduplicated symmetric graph and boundary-safe traversal; 100 results pass independence, maximality, and coverage checks for vertices appearing in the input. The repaired k-truss case corrects the input header, edge ordering, and traversal bounds; full edge membership matches an independent reference. Its source applies a common-neighbor predicate, not iterative k-truss decomposition. These cases are marked; invalid original-input timings are excluded.

Community detection and independent set can produce different valid heuristic solutions. We check unique node membership and modularity for the former, and solution properties and sizes for the latter. Independent-set mean sizes are approximately 438,942 without ADE and 407,312 with default ADE, so the comparison does not measure acceleration for an identical output. Default and generated pipelines retain identical summaries or quality statistics in these two cases.

\subsection{Application Performance and Stage Effects}
Relative to $D0$, $G1$ achieves confirmed speedups in 10 cases across eight programs and confirmed regressions in two; seven cases produce identical binaries, and four do not meet the classification criteria. $D1$ versus $D0$ improves six programs; $G1$ versus $D1$ improves five cases across three programs. Changes in confirmation-batch median time are $+0.84\%$ for betweenness, $+1.98\%$ for bipartition, and $-3.61\%$ for minimum spanning tree, all below 5\% in magnitude; betweenness has mixed paired directions. GAP connected components starts at about 28\,ms, below the baseline threshold despite lower observed times.

Table~\ref{tab:factorial} shows that the combined points-to pipeline improves on either stage alone. HITS and matrix completion primarily benefit from partitioning, without an additional effective execution rewrite.
\begin{table}[t]
\centering\small
\caption{Factorial comparison for points-to analysis on SQLite. Screening times in seconds; optimization refers to the execution module.}
\label{tab:factorial}
\begin{tabular}{lrr}
\toprule
Partition & Optimization off & Optimization on\\
\midrule
Default & 380.187 & 186.271\\
Generated & 66.124 & 40.184\\
\bottomrule
\end{tabular}
\end{table}
With the same execution pipeline, generated versus manual partitions reduce SQLite time from 44.695 to 38.211 seconds (14.51\%) and Duktape from 0.818 to 0.718 seconds (12.27\%). These end-to-end comparisons allow rewrites to depend on the realized representation.

The baseline without ADE is also important: Jester-3 takes 0.838 seconds without ADE, 1.596 with default ADE, and 0.309 with our pipeline. HITS takes 1.092, 0.551, and 0.322 seconds, but our pipeline uses 52.94\,MiB compared with 32.66\,MiB without ADE. For betweenness, peak resident set size (RSS) falls from 313.73 to 191.00\,MiB. Repaired independent set and k-truss are 5.95\% and 8.36\% slower in confirmation, while screening peak RSS falls from 536.53 to 296.96\,MiB and 110.30 to 91.83\,MiB. Memory reductions are not classified as speedups.

\subsection{Work Estimates and Analysis Cost}
For HITS and matrix completion, 42 growth-work statistics agree with diagnostics and 219 operation frequencies are checked. MovieLens-1M initialization falls from 35,795,644 to 19,607,000 positions and relocation from 41,043,789 to 16,665,380. An auxiliary Jester-1 partition retains 24,983 row keys and 100 column keys (25,083 total), but changes the local extent of 24,983 inner instances. Initialization falls from 626,485,659 to 2,385,460 and relocation from 624,203,931 to 3,198,468, with maximum extent 102. The outer structure adds 100 initialized and 6,070 relocated positions; all 18 diagnostic fields agree. The savings arise from representation changes rather than fewer input elements processed.

Each method runs three times on nine cases from four programs. Table~\ref{tab:analysis} sums per-case median generation times. Selective evaluation preserves exhaustive replay's choices at 8.630 versus 127.952 seconds, approximately 66\% below replay with reuse (25.353). Combining reuse with selectivity takes 11.451 seconds: equivalence checking can outweigh saved replay.
\begin{table}[t]
\centering\small
\caption{Analysis cost: sum of nine case medians, in seconds.}
\label{tab:analysis}
\begin{tabular}{lr}
\toprule
Method & Time\\
\midrule
Aggregate model & 2.707\\
Exhaustive ordered replay & 127.952\\
Exhaustive replay + simulation reuse & 25.353\\
Selective exact evaluation & 8.630\\
Selective exact + simulation reuse & 11.451\\
\bottomrule
\end{tabular}
\end{table}
Aggregate and exhaustive choices agree in six cases and differ in three. For MovieLens-1M, the exact model splits the default domain, but the observed 4.26\% time reduction is below the confirmation threshold. Selective replay therefore reduces the cost of obtaining the exhaustive model's choice; it does not establish a runtime advantage over aggregation.

Across 181 measured partitions in six small legal spaces from three programs, aggregation selects the screening-time minimum in five cases; the sixth differs by 0.046\%, below the criterion. The current implementation retains these six choices. Across nine cases and 81 price combinations, scaling initialization and relocation prices independently from 0.5 to 2 times their values leaves choices unchanged.

\subsection{Cross-Input Reuse and Preparation}
Executables generated from matrix completion/Jester-1, HITS/cit-HepPh, and points-to/SQLite are reused on eight other existing inputs without target-side profiling, configuration generation, or compilation. All pass their result checks; Jester-2, Jester-3, HepTh, Lua, and Duktape have confirmed gains. The SQLite-generated analyzer reduces Lua and Duktape time by 87.11\% and 81.09\% and outperforms both single-stage versions.

Separate SQLite preparation takes 3,657.530 seconds for observation, generation, compilation/optimization, validation, and incomplete attempts. Existing observations and a selected partition are reused; human pauses, toolchain construction, and evaluation are excluded. Default, instrumented, and generated versions pass a complete 18,470,438-relation check. Confirmation times of 366.441 and 37.742 seconds imply an 89.70\% reduction and 328.699 seconds saved per run. Break-even is
\begin{equation}
 \left\lceil\frac{3657.530}{328.699}\right\rceil=12
\end{equation}
same-input reuses. Fourteen scored pairs save 4,599.734 seconds, exceeding preparation by 942.203 seconds. For inputs $x_j$, default/generated times $T_D(x_j),T_G(x_j)$, and preparation cost $C_{\mathrm{prep}}$, reuse pays off when
\begin{equation}
 \sum_{j=1}^{q}\bigl(T_D(x_j)-T_G(x_j)\bigr)>C_{\mathrm{prep}},
\end{equation}
where $q$ is the number of executions. Changing inputs changes the realized saving.

\section{Related Work}
MEMOIR provides collection SSA~\cite{memoir}; ADE adds enumeration, sharing, propagation, and conversion elimination~\cite{ade}. Our additions select legal partitions using instance growth and registration order, then rewrite realized layouts and computations.

Cozy synthesizes structures from queries and updates~\cite{cozy}; CRES uses complexity-guided container replacement~\cite{cres}; the Data Calculator composes storage primitives and costs~\cite{calculator}. Rubin et al. simulate layouts and cache results~\cite{rubin}; our replay reassigns identifiers before simulating instance growth, with objective bounds limiting evaluation. Finch models tensor lifecycles and formats~\cite{finch2025}; Galley uses sparse planning statistics~\cite{galley2025}. Our focus is enumeration sharing, storage extent, and result uses.

\section{Conclusion}
Registration order and lifecycles expose costs hidden by aggregate sizes. Selective replay reduces analysis; representation-aware rewrites reduce computation. Count-elimination plans connect selection to checked rewrites. Measurements report gains, time--memory tradeoffs, and preparation costs.

\bibliographystyle{IEEEtran}
\bibliography{references}
\end{document}